\documentclass[%
 aip,
 amsmath,amssymb,
reprint, onecolumn 
]{revtex4-1}
\pdfoutput=1

\usepackage{graphicx}
\usepackage{dcolumn}
\usepackage{bm}

\usepackage[utf8]{inputenc}
\usepackage[T1]{fontenc}
\usepackage{mathptmx}
\usepackage{etoolbox}
\usepackage{xcolor}

\makeatletter
\def\@email#1#2{%
 \endgroup
 \patchcmd{\titleblock@produce}
  {\frontmatter@RRAPformat}
  {\frontmatter@RRAPformat{\produce@RRAP{*#1\href{mailto:#2}{#2}}}\frontmatter@RRAPformat}
  {}{}
}%
\makeatother
\begin{document}


\title{Large Nonclassical Probability Transport on a Ring}

\author{Shiloh Kiu}
 \affiliation{School of Mathematics and Physics, Xiamen University Malaysia, 43900 Sepang, Malaysia}
 
\author{Tomasz Paterek}
 \email{tomasz@paterek.info}
\affiliation{School of Mathematics and Physics, Xiamen University Malaysia, 43900 Sepang, Malaysia}
\affiliation{Institute of Theoretical Physics and Astrophysics, Faculty of Mathematics, Physics and Informatics, \\ University of Gdańsk, 80-308 Gdańsk, Poland}
\affiliation{Centre for Photonics and Quantum Communication Technology, Indian Institute of Technology Roorkee, \\ Roorkee 247667, India}

\author{Arseni Goussev}
\affiliation{Quantum Physics Corner Ltd, 20--22 Wenlock Road, London N1 7GU, United Kingdom}

\date{\today}

\begin{abstract}
We derive classical bounds on probability transfer through a point, for a particle moving on a circle. For unidirectional angular momentum distributions, these limits characterize the absence of backflow and overflow in classical mechanics. With angular momenta of both signs, violations of the bounds reveal nonclassical probability transport, where quantum interference produces probability flows that are incompatible with the angular momentum distribution alone. We optimize the quantum violations and show analytically that the quantum probability transfer can exceed the classical bounds by at least $\tfrac{1}{2}$, with strong evidence that this value is the supremum. This violation is remarkably large compared with standard quantum backflow, whose maximum is approximately $0.11$ for a particle on a ring and $0.04$ for the corresponding problem on the line. Moreover, substantial violations can occur even at small angular momenta, and there exist quantum states with simultaneous nonclassical transport in clockwise and counter-clockwise directions.
\end{abstract}

\maketitle

\section{Introduction}

Quantum interference can modify or even suppress probability transport that is classically allowed.
Prominent examples include Anderson localization~\cite{Anderson1958}, weak localization in disordered systems~\cite{Bergmann1983}, and dynamical localization in classically chaotic systems~\cite{Grempel1984}. Quantum graphs provide a particularly transparent setting for exploring quantum--classical correspondence, allowing localization to be described exactly in terms of coherent sums over classical paths, as elegantly demonstrated by Smilansky and collaborators~\cite{KottosSmilansky1997,SchanzSmilansky2000}. 

Another striking manifestation of nonclassical transport is quantum backflow: a freely evolving particle can exhibit a negative probability current even when its state contains only nonnegative momenta~\cite{BrackenMelloy1994,EvesonFewsterVerch2005,Berry2010,Yearsley_et_al2012,BrackenMelloy2014}. For a particle moving along a line, this effect is fundamentally limited, with less than approximately $4\%$ of the total probability flowing against the direction of momentum~\cite{BrackenMelloy1994,EvesonFewsterVerch2005,Penz2006,Fewster2025}. Moreover, attaining this upper bound requires highly exotic wave functions, while more physically accessible states yield backflow below $1.6\%$ even in theory~\cite{EvesonFewsterVerch2005,Yearsley_et_al2012,Halliwell2013,Eliezer2020,Palmero2013,Miller2021,BarbierGoussev2021,Daniel2022}. These small values pose a significant challenge for experimental observation and motivate the search for alternative settings in which backflow can be enhanced.

Circular confinement offers a particularly promising alternative. For a particle on a ring, the maximal time-integrated backflow current exceeds the corresponding bound for motion on a line by more than a factor of three, while substantial backflow can be achieved using simple superpositions with finite mean energy~\cite{Goussev2021,GoussevEtAl2024}. Combined with the finite spatial extent of the system, these features make circular geometry attractive both for theoretical investigations and for prospective experimental realizations~\cite{Ghosh2023,Zhang2025}.

The standard formulation of quantum backflow, both on a line and on a ring, restricts wave functions to nonnegative momentum or angular momentum components. While this restriction makes a negative probability current an unambiguous signature of backflow, it excludes a broad class of quantum states and imposes demanding requirements on their preparation and verification. A more general formulation of nonclassical probability transport, encompassing backflow and reentry on the line~\cite{Goussev2019}, was recently developed by identifying violations of classical bounds on probability transfer for particles moving in one spatial dimension~\cite{PaterekGoussev2026}. This approach removes the restrictions on both momentum direction and initial spatial localization. Allowing momentum components of both signs leads to substantially larger violations of the classical bounds: the maximum reaches nearly $0.13$, compared with $0.04$ for states with unidirectional momentum.

This motivates extending the general framework to circular geometry. Unlike the standard formulation, the extension allows both positive and negative angular momentum components, which introduces a complication: negative probability currents can also occur in classical mechanics. We therefore first derive classical bounds on probability transfer through a point on a ring, for arbitrary angular momentum distributions. We then show analytically that quantum states can violate these bounds by at least $1/2$, roughly four times the corresponding maximal violation for general motion on a line and unidirectional motion on a ring. Numerical evidence strongly suggests that this is also the maximum possible violation and we provide a rigorous proof of the supremum for a particular physical arrangement.
We also note that for general quantum backflow on the line, the analytical lower bound is already close to the numerical estimate on the highest nonclassical transport~\cite{Zaw2022,ZawScarani2025,PaterekGoussev2026}.
For standard backflow on a ring, an explicit trial state likewise yields a value close to the estimated maximum~\cite{GoussevEtAl2024}, while the bounds available for the standard linear problem are considerably less tight~\cite{Trillo2023}.
Our construction of the lower bound also provides insight into the nature of the optimizing states, suggesting that they differ substantially from those for linear motion. In particular, whereas large violations on the line benefit from momentum distributions with long tails extending in both directions, we find evidence that the optimal angular momentum distribution on the ring has a definite sign.

Finally, Ref.~\onlinecite{PaterekGoussev2026} showed that nonclassical probability transport on a line can occur only in one direction. In contrast, we demonstrate with highly symmetric wave functions that substantial nonclassical probability flows in clockwise and counter-clockwise directions can be present simultaneously.

\section{Classical bounds}

Consider a classical point particle of mass $M$ (or an ensemble of non-interacting particles) freely rotating on a circle of radius $R$ in the $xy$ plane. 
We take the right-handed Cartesian coordinate system, in which the corresponding Hamiltonian is:
\begin{equation}
H = \frac{L^2}{2 I} = \frac{L^2}{2 M R^2},
\end{equation}
where $L = L_z$ is the angular momentum and $I=MR^2$ is the moment of inertia. A key feature of classical mechanics is its description in terms of phase space, with a nonnegative probability density $f(\phi,L|t)$ defined over the angular coordinate $\phi$ and angular momentum $L$. Here, $\phi$ is the angle in polar coordinates with origin at the center of the circle.
The density is normalized according to
\begin{equation}
\int_{-\infty}^{\infty} dL \int_{0}^{2 \pi} d\phi f(\phi, L | t) = 1, \quad \text{ for all } t.
\end{equation}
The marginal angular momentum distribution is obtained by integrating over the angular coordinate:
\begin{equation}
\Lambda(L|t) = \int_{0}^{2 \pi} d\phi f(\phi, L | t) \, .
\label{EQ_L_MARGINAL}
\end{equation}
Since angular momentum is conserved, the marginal distribution remains unchanged in time, $\Lambda(L|t) = \Lambda(L)$, and the angular coordinate evolves according to $\phi_t = \phi_0 + L t / I$.
Consequently, the phase space distribution satisfies:
\begin{equation}
f(\phi, L | t) = f(\phi - Lt/I, L | 0).
\end{equation}
To account for particles completing multiple rotations during the time interval of interest, we allow the angular coordinate $\phi$ to take values beyond $2\pi$, while retaining the periodicity of the probability density:
\begin{equation}
f(\phi + 2 \pi n, L | t) = f(\phi, L | t), \quad \text{for all } \phi \text{ and } n = 1,2,3, \dots
\label{EQ_CYCLIC}
\end{equation}
With this notation, we now derive bounds on the probability transfer through an arbitrary point on the ring.

\subsection{Classical Probability Transfer Bounds}

Consider the motion on the ring for a fixed time $T$.
For an arbitrary angular momentum distribution, it is convenient to introduce the following quantity:
\begin{equation}
L_n = n \,  I \omega \quad \textrm{with} \quad n = 1,2,3, \dots
\end{equation}
where $L_n$ denote the angular momentum for which the particle completes $n$ full revolutions in time $T$, 
and $\omega = \frac{2\pi}{T}$ is the corresponding angular velocity. If the angular momentum lies in the range $L \in (0,L_1]$, the particle can cross a given point on the circle at most once in time $T$. At $L = L_1$, the particle returns to its initial angle after one full revolution, which we count as a single crossing. If $L \in (L_1, L_2]$ the particle can cross the point at most twice, and so on. In general,
\begin{align*}
& \text{if} \quad L_{n-1} < L \le L_n \quad \text{then} \quad \le n ~\text{counterclockwise crossings.}
\end{align*}
Accordingly, for angular momentum $L \in (0, L_1]$, the probability transferred through the point $\phi = 0$ within time $T$ is given by:
\begin{eqnarray}
\mathcal{T}_1 & = & \int_0^{L_1} dL \int_{- 2 \pi L / L_1}^{0} d \phi \, f(\phi, L | 0) \nonumber \\
& \le & \int_0^{L_1} dL \int_{- 2 \pi}^{0} d \phi \, f(\phi, L | 0) \nonumber \\
& =& \int_0^{L_1} dL \, \Lambda(L) = P^{(1)}_+,
\end{eqnarray}
where $2 \pi L / L_1 = L T / I$ is the angular distance traversed by a particle with angular momentum $L$. 
The inequality follows from extending the $\phi$ integration limits to the full circle, recalling that $L/L_1 \le 1$, and using the non-negativity of $f(\phi, L \mid 0)$. 
In the final step, we used the definition of the marginal distribution in Eq.~\eqref{EQ_L_MARGINAL} and denoted by $P_+^{(1)}$ the probability that the particle's angular momentum lies in the range $L \in (0, L_1]$.

If, in turn, the angular momentum lies in the range $L \in (L_1, L_2]$, the particle completes one full revolution and a fraction of a second. 
In this case, the probability transferred through point $\phi = 0$ within time $T$ admits the following bound:
\begin{eqnarray}
\mathcal{T}_2 & = & \int_{L_1}^{L_2} dL \int_{- 2 \pi L / L_1}^{0} d \phi \, f(\phi, L | 0) \nonumber \\
& \le & \int_{L_1}^{L_2} dL \int_{- 4 \pi}^{0} d \phi \, f(\phi, L | 0) \nonumber \\
& =& 2 \int_{L_1}^{L_2} dL \int_{- 2 \pi}^{0} d \phi \, f(\phi, L | 0) \nonumber \\
& = & 2 \int_{L_1}^{L_2} dL \, \Lambda(L) = 2 P^{(2)}_+.
\end{eqnarray}
Here, $1 < L/L_1 \le 2$, and hence we extended the $\phi$ integration limits to two full revolutions to obtain the inequality. 
In the next step, we applied the periodicity condition in Eq.~\eqref{EQ_CYCLIC} to reduce the integral to a single revolution, enabling us to express the result in terms of the angular momentum marginal. 
Finally, $P_+^{(2)}$ denotes the probability that the particle's angular momentum lies in the range $L \in (L_1, L_2]$.

An analogous argument holds for any interval $L \in (L_{n-1}, L_n]$. Since negative angular momentum only reduces the net transferred probability, we obtain the following upper bound on the total probability transfer, $\mathcal{T} = \mathcal{T}_1 + \mathcal{T}_2 + \dots$, through $\phi = 0$ in time $T$:
\begin{equation}
\mathcal{T} \le P_+^{(1)}+2P_+^{(2)}+3P_+^{(3)}+ \dots \, .
\label{EQ_UPPER}
\end{equation}
where $P_+^{(n)}$ is the probability that the particle's angular momentum lies in the interval $L \in (L_{n-1}, L_n]$. 
Alternatively, Eq.~\eqref{EQ_UPPER} can be understood directly by counting the number of crossings through $\phi = 0$, and we note that the same bound holds for any $\phi$.

Similarly, we define $P_-^{(n)}$ as the probability that the particle's angular momentum is negative and lies in the interval $L \in [-L_n, -L_{n-1})$. The same argument as above shows that the total probability transfer admits the following lower bound:
\begin{equation}
-P_-^{(1)}-2P_-^{(2)}-3P_-^{(3)}- \dots \le \mathcal{T} \, .
\label{EQ_LOWER_B}
\end{equation}
Combining Eqs.~\eqref{EQ_UPPER} and \eqref{EQ_LOWER_B} yields the final classical limits:
\begin{equation}
-\sum_{n=1}^\infty n \, P_-^{(n)} \le \mathcal{T} \le \sum_{n=1}^\infty n \, P_+^{(n)}.
\label{EQ_CB}
\end{equation}

Historically, quantum backflow was introduced as a phenomenon whereby a particle with strictly positive momentum can nevertheless exhibit probability transport in the negative direction. The bounds derived above encompass this phenomenon as a special case for rotational motion. When the angular momentum is strictly positive, the lower bound vanishes, and the left-hand inequality reduces to the requirement that no probability transport occurs in the negative rotational direction. Similarly, the vanishing of the upper bound for strictly negative angular momentum expresses the absence of backflow in the opposite rotational direction.

More recently, Ref.~\onlinecite{Fewster2025} introduced the concept of ``overflow'' in the context of linear motion. It describes the situation whereby a particle with strictly positive momentum is found further along the direction of motion than would be expected based solely on its momentum distribution. While this effect cannot occur over a single time interval, it can arise when probability currents are considered over multiple time intervals. The bounds derived here allow us to formulate a particularly clear definition of overflow for rotational motion. We refer to overflow as the violation of the upper (lower) bound in Eq.~\eqref{EQ_CB} by a particle with strictly positive (negative) angular momentum. We will demonstrate this phenomenon with concrete examples for rotational motion, showing that, unlike in the case of linear motion, overflow can already occur over a single time interval.

Backflow and overflow are thus associated with unidirectional angular momentum distributions. For more general angular momentum distributions, we refer to violations of the derived classical bounds simply as nonclassical probability transport. Their nonclassical character stems from the incompatibility between the observed probability transport and what is permitted by the underlying angular momentum distribution.

\section{Quantum violations}

We show now that quantum mechanics violates the classical bounds, and that the violation is in fact substantial. 
We first derive the expressions for the probability current and probability transfer, then optimize the latter and present numerical estimates. 
Analytical bounds and a comparison with previous results are presented in the next section.

The quantum-mechanical Hamiltonian of a rotating particle is given by:
\begin{align}
\hat{H} = \frac{\hat{L}^2}{2MR^2}=-\frac{\hbar^2}{2MR^2}\frac{d^2}{d\phi^2} \, ,
\end{align}
and admits the following eigenfunctions and eigenvalues:
\begin{align}
\varphi_m(\phi) & = \frac{1}{\sqrt{2 \pi}} e^{i m \phi},
\qquad
E_m=\frac{m^2 \hbar^2}{2MR^2} \quad \text{with} \quad m = 0, \pm 1, \pm 2, \dots
\end{align}
Accordingly, a general quantum state of the rotating particle at time $t$ is given by:
\begin{equation}
\psi(\phi,t)=\sum_{m=-\infty}^\infty c_m \varphi_m(\phi) e^{-i\frac{t}{\hbar}E_m} ,
\quad \text{with} \quad \sum_{m=-\infty}^\infty |c_m|^2=1.
\label{EQ_GEN_STATE}
\end{equation}

\subsection{Quantum probability transport}

To determine the probability transferred through a point on the ring, we first compute the probability current and then integrate it over time. 
The azimuthal probability current was derived in Ref.~\onlinecite{Goussev2021} and is given by:
\begin{align}
j(\phi,t)
&=\frac{\hbar}{MR^2}\text{Im}\left(\psi^*(\phi,t)\frac{\partial\psi(\phi,t)}{\partial\phi}\right) \nonumber \\
&=\frac{\hbar}{4\pi MR^2}\sum_{m,n=-\infty}^\infty (m+n)c_m^*c_ne^{-i(m-n)\phi+i\frac{t}{\hbar}(E_m-E_n)},
\label{j}
\end{align}
where in the last line we used Eq.~\eqref{EQ_GEN_STATE}. 
The expression for the quantum probability transfer across a point at angle $\phi$ takes a particularly simple form for the symmetric time integral:
\begin{equation}
\mathcal{T}_{\mathbf{QM}} = \int_{-T/2}^{T/2}j(\phi,t) dt .
\end{equation}
Since only the exponential factor containing the energy differences depends on time, direct integration yields:
\begin{equation}
\mathcal{T}_{\mathbf{QM}}(\phi, \alpha) = \frac{\alpha}{\pi}\sum_{m, n=-\infty}^\infty (m+n)c_m^*c_n\mathrm{sinc}{\left[\alpha(m^2-n^2)\right]}e^{-i(m-n)\phi},
\label{EQ_T_QM}
\end{equation}
where $\mathrm{sinc}(x) = \sin(x) / x$ and we have introduced the dimensionless rescaled time:
\begin{equation}
\alpha=\frac{\hbar T}{4MR^2}.
\end{equation}

\subsection{Optimality condition}

To optimize the quantum violations, we must evaluate the probabilities entering the classical bounds. In the upper bound of Eq.~\eqref{EQ_CB}, the probabilities of observing specific values of angular momentum are multiplied by the maximum number of times a classical particle with that angular momentum can cross a given point on the circle within time $T$. For the general quantum state in Eq.~\eqref{EQ_GEN_STATE}, we therefore obtain:
\begin{equation}
    \mathcal{B}_+ = \sum_{n = 1}^{\infty} n \, P_+^{(n)} =   
    \sum_{m=1}^{\infty}\left\lceil m\frac{2\alpha}{\pi}\right\rceil|c_m|^2,
    \label{EQ_UBOUND}
\end{equation}
where $\lceil m \hbar / L_1 \rceil = \lceil 2 m \alpha / \pi \rceil$ gives the maximum number of crossings. 
Similarly, the lower bound takes the form:
\begin{equation}
    \mathcal{B}_- = - \sum_{n = 1}^{\infty} n \, P_-^{(n)} = \sum_{m=-\infty}^{-1} \left\lfloor m\frac{2\alpha}{\pi}\right\rfloor|c_m|^2,
    \label{EQ_BBOUND}
\end{equation}
where this time $- \lfloor m \hbar / L_1 \rfloor = - \lfloor 2 m \alpha / \pi \rfloor$ gives the maximum number of crossings (in the negative direction).

To determine whether the quantum predictions violate the classical bounds, we introduce the following figures of merit, which are nonpositive in classical mechanics:
\begin{eqnarray}
\Delta_{+} & = & \mathcal{T}_{\mathbf{QM}} - \mathcal{B}_+ \, , \\
\Delta_{-} & = & - \mathcal{T}_{\mathbf{QM}} + \mathcal{B}_- \, .
\end{eqnarray}
We focus on optimizing $\Delta_{+}$, as the procedure is identical for $\Delta_{-}$. 
Using Eq.~\eqref{EQ_T_QM} together with the explicit form of the upper bound, this figure of merit can be written as:
\begin{equation}
\Delta_{+}(\phi,\alpha) = \sum_{m , n =-\infty}^{\infty} c_m^* \,  F_{mn}(\phi,\alpha) \,  c_n
\label{Delta}
\end{equation}
with
\begin{equation}
F_{mn}(\phi,\alpha)=\frac{\alpha}{\pi}(m+n)\mathrm{sinc}{\left[\alpha(m^2-n^2)\right]}e^{-i(m-n)\phi}-\left\lceil m\frac{2\alpha}{\pi} \right\rceil \Theta_{m\ge1}\delta_{mn} \, ,
\label{EQ_O_MATRIX}
\end{equation}
where $\delta_{mn}$ is the Kronecker delta and $\Theta_{m\ge 1}$ is the discrete Heaviside step function, equal to $1$ for $m \ge 1$ and $0$ otherwise. 
Our aim is to maximize Eq.~\eqref{Delta} subject to the normalization of the quantum state. 
We therefore introduce the following real-valued functional:
\begin{equation}
I[\{c_m\}]=\Delta_+(\phi,\alpha)-\lambda\left(\sum_{m=-\infty}^\infty|c_m|^2-1\right) \, ,
\end{equation}
where $\lambda$ is the Lagrange multiplier. 
Requiring that the functional derivatives with respect to $c_m^*$ vanish yields the optimality condition in the form of the eigenvalue problem for an infinite matrix $F$:
\begin{equation}
\sum_{n=-\infty}^{\infty}F_{mn}(\phi,\alpha)c_n=\lambda \, c_m \, .
\label{eigen}
\end{equation}
Substituting this back into Eq.~\eqref{Delta}, we find that the maximum value of $\Delta_+(\phi, \alpha)$ is given by:
\begin{equation}
\sup_{\psi} \Delta_+(\phi,\alpha)=\sup\lambda \, .
\end{equation}

It is clear from the physical setting that the optimal violation does not depend on the value of $\phi$, i.e., the point across which the probability transport is measured. Mathematically, this follows from the relation $F(\phi, \alpha) = U F(0, \alpha) U^{\dagger}$, where $U = \mathrm{diag}(e^{-i m \phi})$ is a unitary matrix. We therefore set $\phi = 0$ in all our numerical computations and most of the analytical estimates below.

\subsection{Numerics}

\begin{figure}[!t]
    \centering
    \includegraphics[width=0.8\linewidth]{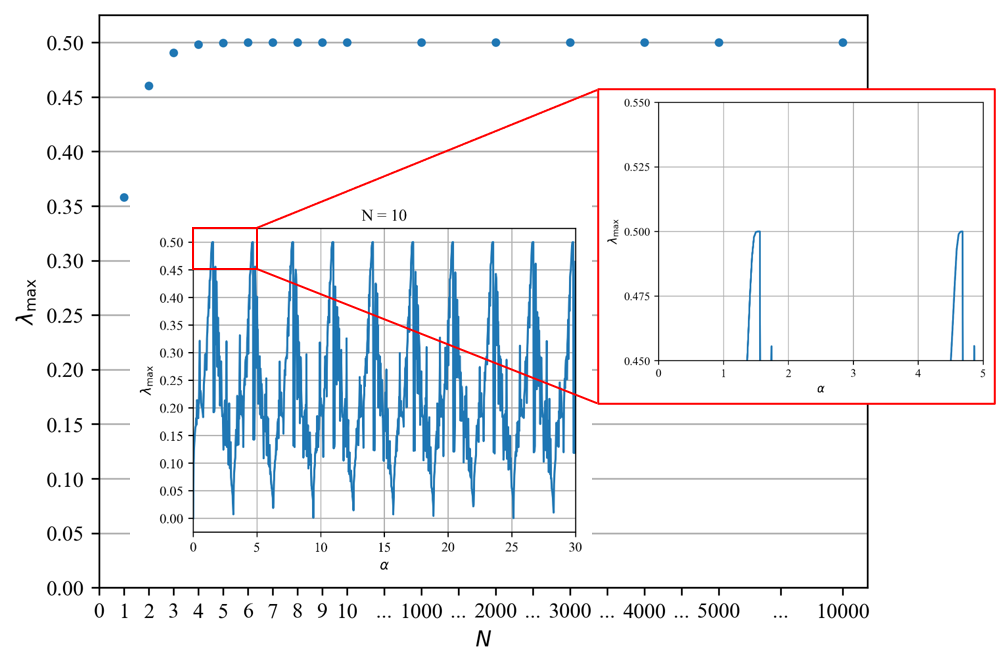}
    \caption{Numerical investigations. The main panel shows the largest eigenvalues of the truncated matrix $F^{(N)}$ in Eq.~\eqref{EQ_TRUNC_F} at $\alpha = \pi/2$ as a function of the truncation parameter $N$, demonstrating rapid saturation at $0.5$. The inset justifies the choice of $\alpha = \pi/2$ by displaying the largest eigenvalue as a function of $\alpha$ for $N = 10$, confirming that the maximum occurs at this value. The same optimum is observed for all studied truncation parameters $N$.}
    \label{FIG_NUM}
\end{figure}

To estimate the largest eigenvalue, we truncate Eq.~(\ref{eigen}) as follows:
\begin{equation}
\sum_{n=-N}^{N}F_{mn}^{(N)}(\phi,\alpha)c_n=\lambda_N c_m
\label{EQ_TRUNC_F}
\end{equation}
The infinite matrix $F$ is thus truncated to an $(2N + 1) \times (2N + 1)$ matrix $F^{(N)}$ whose eigenvalues converge to those of the original problem as $\lim_{N \to \infty} \lambda_N = \lambda$. 
Furthermore, note that $F^{(N)}$ contains the truncated matrices for smaller $N$ as principal submatrices. 
By the Cauchy interlacing theorem, the largest eigenvalue of $F^{(N)}$ increases monotonically with $N$.

\begin{figure}[!t]
    \centering
    \includegraphics[width=0.7\linewidth]{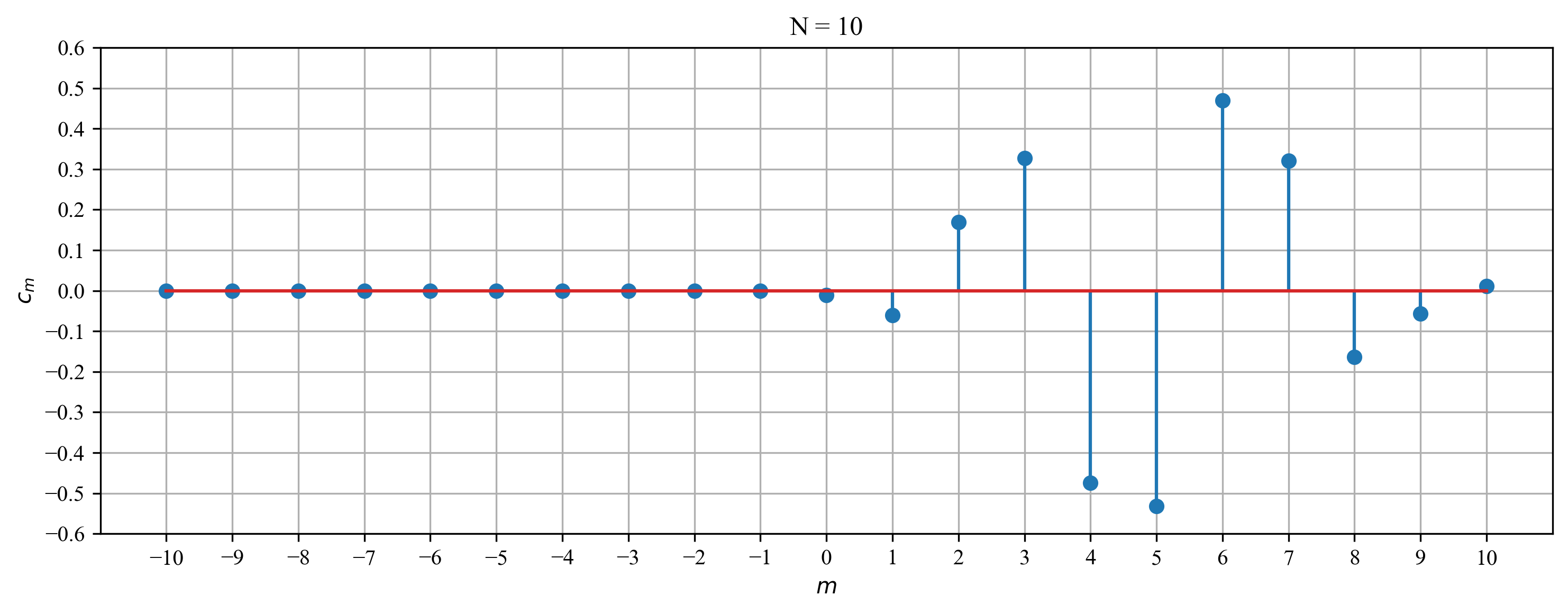}
    \caption{Expansion coefficients of the eigenstate yielding the largest violation of the classical upper bound in Eq.~\eqref{EQ_CB} for $N = 10$. Note that the state has negligible support on negative angular momenta (and therefore gives rise to overflow). This contrasts with the corresponding problem on a line, where the optimal states exhibit support on both positive and negative momenta.}
    \label{FIG_OPT_STATE}
\end{figure}

Fig.~\ref{FIG_NUM} summarizes our numerical results. We varied the truncation parameter $N$ up to $10^4$ and observed that, for any fixed $N$, the maximum eigenvalue is attained at $\alpha = \pi/2$ and rapidly saturates at $\lambda_{\max} = 0.5$ as $N$ increases. 
Table~\ref{TAB_MAX_L} lists the explicit largest eigenvalues for several values of $N$. 
We also examined the eigenstates corresponding to the largest eigenvalues across different values of $N$. As shown in Fig.~\ref{FIG_OPT_STATE}, these optimal states are supported almost exclusively on positive angular momenta. Specifically, for $N > 5$, all coefficients $c_m$ with negative $m$ satisfy $|c_m| < 0.01$. This behavior contrasts with the corresponding problem on a line, where the optimal states are supported on both positive and negative momenta~\cite{PaterekGoussev2026}.

\begin{table}[!b]
\caption{\label{TAB_MAX_L} Maximum eigenvalues $\lambda_{\max}$ of the matrix $F^{(N)}$ rapidly approach $0.5$ as the truncation parameter $N$ increases (first row). Analytical lower bounds on $\lambda_{\max}$, obtained from the principal submatrix $S^{(N)}$ of $F^{(N)}$, supported solely on nonnegative angular momenta, converge to $\lambda_{\max}$ as $N$ increases (second row). In the second row, the first four values correspond to the largest eigenvalues given in Eq.~\eqref{EQ_LOWER_AN}, whereas the last three values were computed numerically.}
\begin{tabular}{c|c|c|c|c|c|c|c}
N & 1 & 2 & 3 & 4 & 5 & 10 & 100 \\ \hline \hline
$\lambda_{\max} \textrm{ of } F^{(N)}$ & 0.3578 & 0.4601 & 0.4906 & 0.4980 & 0.4996 & 0.5000 & 0.5000 \\ \hline
$\lambda_{\max} \textrm{ of } S^{(N)}$ & $1/\pi$ & $\sqrt{2}/\pi$ & $(1 + \sqrt{13})/3\pi$ & $\sqrt{22}/3\pi$ & &  &  \\
& $\simeq$ 0.3183 & $\simeq$ 0.4502 & $\simeq$ 0.4887 & $\simeq$ 0.4977 & 0.4995 & 0.5000 & 0.5000
\end{tabular}
\end{table}

\section{Analytical lower bounds}

Most of the properties observed numerically can be established analytically. We first derive good lower bounds on the maximum eigenvalue directly from the Cauchy interlacing theorem, and then demonstrate that $\lambda_{\max} \ge 1/2$. Note that a lower bound is of primary physical interest, as it guarantees possibly achievable degree of nonclassicality.

\subsection{Small truncation parameter}

Assume $\alpha = \pi/2$ and consider small values of $N$. Let us focus on the principal submatrix of $F^{(N)}$ restricted to nonnegative indices $m, n = 0, 1, 2, \dots, N$, which we denote by $S^{(N)}$. 
As shown in Appendix~\ref{SEC_APP_SN}, $S^{(N)}$ has the following matrix elements:
\begin{equation}
S_{mn}^{(N)} = \frac{1}{\pi (n-m)} (-1)^m \quad \text{for odd} \quad n - m.
\end{equation}
All other elements vanish. Consequently, the matrix $S^{(N)}$ exhibits a checkerboard pattern and can be rewritten in block form via a permutation matrix $P$:
\begin{equation}
B^{(N)} = P \, S^{(N)} \, P^{T},
\label{EQ_PSP}
\end{equation}
which reorders the basis vectors such that those corresponding to even indices $0, 2, 4, \dots$ appear first:
\begin{equation}
P^T = (e_0, e_2, e_4, \dots, e_1, e_3, e_5, \dots),
\end{equation}
where $e_j$ is the $j$th standard basis column vector, i.e., a vector of zeros with a single $1$ in the $j$th position. 
Equation~\eqref{EQ_PSP} then evaluates to:
\begin{equation}
B^{(N)} =
\begin{pmatrix}
0 & A
\\
A^T & 0
\end{pmatrix} \, ,
\label{EQ_SN}
\end{equation}
where the diagonal $0$ entries denote zero block matrices. When $N$ is odd, $A$ is a square matrix of dimension $\frac{N+1}{2} \times \frac{N+1}{2}$, whereas for even $N$, $A$ is a rectangular matrix of dimension $\left(\frac{N}{2}+1\right) \times \frac{N}{2}$. 
The characteristic polynomial of $B^{(N)}$ depends solely on the matrix $A$, which effectively reduces the dimension of the problem by half. 
Assuming that $A$ has dimension $p \times q$, standard results in linear algebra~\citep{meyer2000matrix} imply:
\begin{eqnarray}
\det(B^{(N)} - \lambda I)
& = & (- \lambda)^{p - q} \det(\lambda^2 I_q - A^T A),
\label{EQ_DET_M}
\end{eqnarray}
where $I_q$ is the $q \times q$ identity matrix. 
It follows immediately that zero is an eigenvalue, while the remaining nonzero eigenvalues appear in opposite-sign pairs $\pm\lambda$ owing to the quadratic dependence on $\lambda$. 
Concretely,
\begin{eqnarray}
N = 1: && \lambda = \pm 1/\pi , \nonumber \\
N = 2: && \lambda = 0, \pm \sqrt{2} / \pi , \nonumber \\
N = 3: && (\pm 1 \pm \sqrt{13}) / 3\pi , \nonumber \\
N = 4: && \lambda = 0, \pm 4/3\pi, \pm \sqrt{22}/3 \pi .
\label{EQ_LOWER_AN}
\end{eqnarray}
Note that all of these calculations involve at most $2 \times 2$ matrices $A$. For $N = 5$ and $N = 6$, the resulting cubic characteristic equation still admits a closed form solution, which is omitted here due to its cumbersome form. The corresponding largest eigenvalues of $S^{(N)}$ are listed in Table~\ref{TAB_MAX_L}.

\subsection{Infinite dimensions}

We derive a lower bound on $\lambda_{\max}$ via the Rayleigh--Ritz variational principle applied to the block-anti-diagonal matrix $B^{(N)}$ using a real trial vector $x = (u \, \, \, d )^T$:
\begin{eqnarray}
\lambda_{\max} & \ge & x^T B^{(N)} x = 
\begin{pmatrix} u^T & d^T \end{pmatrix} 
\begin{pmatrix}
0 & A
\\
A^T & 0
\end{pmatrix}
\begin{pmatrix} u \\ d \end{pmatrix} = 2 u^T A d.
\end{eqnarray}
Since we will take the limit $N \to \infty$, we restrict our attention to odd truncation parameters $N = 2M + 1$, for which the matrix $A$ is square of dimension $(M+1) \times (M+1)$ with entries:
\begin{equation}
A_{mn} = \frac{1}{\pi (2n - 2m + 1)} \quad \text{for} \quad m,n=0,1,\dots, M \, .
\label{EQ_A}
\end{equation}
Indeed, the entries of $A$ are given by the elements of the matrix $S$ with an even first index and an odd second index, i.e., $A_{mn} = S_{2m, 2n+1}$, which recovers Eq.~\eqref{EQ_A}. 
Our trial vector has the following real components:
\begin{align}
u_m & = \frac{1}{\sqrt{2(M+1)}} (-1)^{-m} , \qquad
d_n = \frac{1}{\sqrt{2(M+1)}} (-1)^n \, .
\end{align}
With this choice
\begin{align}
2 u^T A d & = 2 \sum_{m,n = 0}^M u_m A_{mn} d_n = \frac{1}{\pi (M+1)} \sum_{m,n=0}^M \frac{(-1)^{(n-m)}}{2(n-m) + 1} \, .
\end{align}
Note that all terms with a fixed difference $k = n - m$ contribute the same value. 
For $k = 0$, these correspond to the main diagonal, yielding $M + 1$ such terms. 
For $k = \pm 1$, we have $n = m \pm 1$, which correspond to the first superdiagonal and subdiagonal, each containing $M$ terms. 
In general, there are $M + 1 - |k|$ terms for a given value of $k$:
\begin{align}
2 u^T A d
& = \frac{1}{\pi (M+1)} \sum_{k=-M}^M (M+1 - |k|) \frac{(-1)^{k}}{2 k + 1} \nonumber \\
& = \frac{1}{\pi} \sum_{k=-M}^M \left( 1 - \frac{|k|}{M+1} \right) \frac{(-1)^{k}}{2 k + 1}.
\end{align}
Let us first consider the sum involving the second term in brackets. 
To remove the absolute value, we split the sum as follows:
\begin{align}
T_2 & = - \frac{1}{\pi (M+1)} \sum_{k=1}^M k \left( \frac{(-1)^{k}}{1 + 2k} + \frac{(-1)^{- k}}{1 - 2k} \right) = - \frac{1}{\pi (M+1)} \sum_{k=1}^M (-1)^k \left( \frac{k}{1 + 2k} + \frac{k}{1 - 2k} \right).
\end{align}
This series exhibits a telescoping structure. Combining the first term in brackets for any index $k$ with the second term for the consecutive index $k+1$ yields $(-1)^k \frac{k}{1+2k} + (-1)^{k+1} \frac{k+1}{1 - 2(k+1)} = (-1)^k$. Consequently, all intermediate terms cancel pairwise. For even $M$, we are left with:
\begin{align}
T_2 & = - \frac{1}{\pi (M+1)} \frac{M}{1+2M} \to 0 \, ,
\end{align}
where the limit is taken as $M \to \infty$. 
Accordingly, the asymptotic value of our lower bound reads:
\begin{align}
\lim_{M \to \infty} ( 2 u^T A d ) & = \frac{1}{\pi} \sum_{k =- \infty}^{\infty} \frac{(-1)^{k}}{2 k + 1} = \frac{1}{2},
\end{align}
where the last equality follows from the complex Fourier series of $e^{-i \theta / 2}$ on the interval $\theta \in (0, 2\pi)$:
\begin{align}
    e^{- i \theta / 2} & = \frac{2}{\pi i} \sum_{k = - \infty}^{\infty} \frac{e^{i k \theta}}{2k+1},
\end{align}
evaluated at $\theta = \pi$.

\section{Analytical upper bound for $\alpha = \pi/2$}

The previous section established a lower bound on the maximal value of $\Delta_+$ by considering the case $\alpha = \pi/2$. We now show that, for this special case, $\Delta_+ \le 1/2$, thereby completing the proof that $1/2$ is the supremum when $\alpha = \pi/2$. The proof relies on properties specific to this value of $\alpha$, and it is not clear how to extend the argument to arbitrary allowed values of $\alpha \ge 0$.

Consider two antipodal points on the circle, at angles $\phi$ and $\phi + \pi$. In Appendix~\ref{APP_UPPER} we show that the quantum probability transports through these two points satisfy
\begin{eqnarray}
\mathcal{T}_{\mathbf{QM}}(\phi, \pi/2) + \mathcal{T}_{\mathbf{QM}}(\phi + \pi, \pi/2) & = & 2 \langle m \rangle, \label{EQ_T_SUM}\\
\mathcal{T}_{\mathbf{QM}}(\phi, \pi/2) - \mathcal{T}_{\mathbf{QM}}(\phi + \pi, \pi/2) & = & 1 - 2 P,
\label{EQ_T_DIFFERENCE}
\end{eqnarray}
where $P \ge 0$ is the initial probability of finding the particle in the semicircle between $\phi$ and $\phi+\pi$, and $\langle m \rangle = \sum_{m = -\infty}^{\infty} m |c_m|^2$ is the mean angular momentum.
Solving these equations for $\mathcal{T}_{\mathbf{QM}}(\phi, \pi/2)$, we obtain the following upper bound on the quantum violation for $\alpha = \pi/2$:
\begin{eqnarray}
\Delta_+ = \mathcal{T}_{\mathbf{QM}}(\phi, \pi/2) - \sum_{m = 1}^\infty m |c_m|^2
= \frac{1}{2} - P + \sum_{m = -\infty}^{-1} m |c_m|^2 \le \frac{1}{2}.
\end{eqnarray}
The inequality follows because $P \ge 0$ and every term in the final sum is nonpositive.

In summary, the arguments given demonstrate that the maximal violation of the classical bounds for rotational motion is at least $1/2$, and assuming $\alpha = \pi/2$ this value provides the supremum. This is nearly four times larger than the corresponding violation for linear motion, where the maximum violation was found to be $0.1281$~\cite{PaterekGoussev2026}. 
Furthermore, states supported entirely on $m \ge 0$ can yield a violation arbitrarily close to $1/2$, consistent with our numerical results. In contrast, for linear motion the numerically obtained optimal states contain both positive and negative momentum components.
Note also that in this case the angular momentum distribution is unidirectional and the classical upper bound is violated. This effect is therefore an example of an overflow, and we emphasize that it is impossible to observe it in the linear motion. Ref.~\onlinecite{Fewster2025} studied overflow on the line but the effect requires multiple time intervals to be observable.

\section{Simultaneous violations}

Allowing arbitrary angular momentum opens the possibility that both bounds in Eq.~\eqref{EQ_CB} can be violated by a single wave function. 
Such simultaneous violations are known to be impossible for a particle on a line. Even when probability transport in opposite directions is measured at different points, the two effects obey a trade-off relation that precludes the simultaneous observation of nonclassical transport in both directions~\cite{PaterekGoussev2026}. 
In contrast, we show that for a particle on a ring, both bounds can be violated simultaneously.

We have already introduced the parameter $\Delta_+$ in Eq.~\eqref{Delta}, with the corresponding matrix elements given in Eq.~\eqref{EQ_O_MATRIX}, whose positive values indicate nonclassical probability transfers for counter-clockwise angular momentum.
Similarly, the quantity $\Delta_-$, whose positive values indicate nonclassical transport for clockwise angular momentum, is associated with the following matrix elements:
\begin{equation}
G_{mn}(\xi,\alpha) = - \frac{\alpha}{\pi}(m+n)\mathrm{sinc}{\left[\alpha(m^2-n^2)\right]}e^{-i(m-n)\xi} + \left\lfloor m\frac{2\alpha}{\pi} \right\rfloor \Theta_{m \le -1}\delta_{mn} \, ,
\label{EQ_G_MATRIX}
\end{equation}
where we have introduced the point $\xi$ on the ring, possibly distinct from the point $\phi$ in $\Delta_+$, across which the probability current is integrated. It turns out that the largest eigenvalue of the sum of the truncated matrices $F^{(N)} + G^{(N)}$ exceeds the largest eigenvalue of each matrix individually, indicating simultaneous violations. We again find that the maximum eigenvalue occurs at $\alpha = \pi/2$ and rapidly saturates with $N$ at $0.5664$ (to four decimal places). The optimal points on the ring satisfy $\phi - \xi = \pi$. For this choice, the solution is highly symmetric: both matrices share the exact same spectrum for any $N$, as they are related by a unitary transformation $F^{(N)}(\phi,\alpha) = U G^{(N)}(\phi + \pi, \alpha) U^{\dagger}$, with $U=e^{-im(2\phi+\pi)}\delta_{-m,n}$, as shown in Appendix~\ref{SEC_APP_U}. Consequently, the optimal violation of each bound is substantial and equals $0.2832$. The corresponding optimal states are likewise symmetric, with expansion coefficients satisfying $c_{-m} = (-1)^m c_m$.

\section{Discussion and conclusions}

Quantum backflow is a prime example of nonclassical probability transport. In its original formulation, one considers the one-dimensional linear motion of a free nonrelativistic particle and demonstrates that the probability of finding the particle to the left of a reference point can increase even when its momentum is strictly directed to the right~\cite{BrackenMelloy1994}. The Bracken--Melloy constant, approximately $0.04$, represents the maximum amount of probability that can flow in the ``wrong'' direction. Remarkably, this nonclassical effect arises in such a simple system, and the Bracken--Melloy bound is independent of the particle's mass, the backflow duration, and Planck's constant~\cite{BrackenMelloy1994}. 
Recently, the absence of backflow in classical mechanics was formulated as an inequality applicable to arbitrary momentum distributions~\cite{PaterekGoussev2026}. While the Bracken--Melloy constant is recovered in the limit of a unidirectional momentum distribution, general momentum distributions permit substantially larger violations, up to approximately $0.13$.

Here, we have taken an analogous step for rotational motion. It was previously established that quantum rotators with a fixed direction of angular momentum can exhibit opposite local probability current, with a maximum probability transfer in the ``wrong'' direction of approximately $0.12$~\cite{Goussev2021}.
We first formalized the absence of this effect for classical rotators and then demonstrated analytically that the optimal violation of the resulting classical bounds is at least $\tfrac{1}{2}$. 
In fact, classical probability transport is limited by two distinct bounds and we showed that both can be violated simultaneously by a single quantum state.

Signatures of quantum backflow in rotational motion have already been experimentally studied~\cite{Ghosh2023,Zhang2025}. To date, these demonstrations have relied on showing that quantum superpositions of individual rotational states exhibit local probability currents outside the range spanned by the local currents of the constituent states. We hope that the substantial violations of the classical bounds derived here will stimulate further experiments probing nonclassical probability transport beyond local currents alone.

\begin{acknowledgments}
We acknowledge the use of ChatGPT (GPT-6) for language editing, verification of mathematical formulas, and suggestions for improving the proof of the upper bound in the case $\alpha = \pi/2$.
\end{acknowledgments}

\appendix

\section{Matrix elements of $S^{(N)}$}
\label{SEC_APP_SN}

From the properties of $F^{(N)}$, one observes that $S^{(N)}$ is symmetric and has a vanishing diagonal. 
Its off-diagonal matrix elements are given by:
\begin{eqnarray}
S_{mn} = \frac{\alpha}{\pi} (m+n) \mathrm{sinc}{(\alpha(m^2 - n^2))} = \frac{1}{\pi (m - n)} \sin\left(\frac{\pi}{2}(m^2 - n^2)\right), \quad \textrm{ for } \quad m,n=0,1,\dots \textrm{ and } m \ne n,
\end{eqnarray}
where we have assumed that $\alpha = \pi/2$. 
Since $m^2 - n^2$ is an integer, the argument of the sine function is an integer multiple of $\pi/2$. Hence, the sine is nonzero only when this multiple is odd, i.e., $m^2 - n^2 = 2l + 1$ for some integer $l$. In this case, $\sin\left(\frac{\pi}{2}(2l+1)\right) = (-1)^l$. 
We now demonstrate that $(-1)^l = (-1)^{m-1}$. 
Since $m^2 - n^2 = (m+n)(m-n)$ and the left-hand side is odd, both factors must also be odd. We write $m + n = 2k + 1$, or $n = 2k + 1 - m$, for some integer $k$. Substituting this parametrization of $n$ into $2l + 1 = m^2 - n^2$ yields $2l + 1 = m^2 - ((2k+1) - m)^2 = 2m(2k+1) - (2k+1)^2$. Equivalently,
\begin{eqnarray}
l & = & \frac{2 m (2k+1) - (2k+1)^2 - 1}{2} = m - 1 + 2(km - k^2 - k).
\end{eqnarray}
Since the last term on the right-hand side is even, it does not contribute to the parity of the exponent of $(-1)$. 
Consequently, the matrix elements of the principal submatrix simplify to:
\begin{equation}
S_{mn}^{(N)} = \frac{1}{\pi (m-n)} (-1)^{m-1} = \frac{1}{\pi (n-m)} (-1)^m \quad \text{for odd} \quad n - m.
\end{equation}

\section{Probability transport through antipodal points}
\label{APP_UPPER}

Here we derive Eqs.~\eqref{EQ_T_SUM} and~\eqref{EQ_T_DIFFERENCE}. Starting from the definition in~\eqref{EQ_T_QM}, we obtain
\begin{eqnarray}
\mathcal{T}_{\mathbf{QM}}(\phi, \pi/2) + \mathcal{T}_{\mathbf{QM}}(\phi + \pi, \pi/2) = \frac{1}{2}\sum_{m, n=-\infty}^\infty (m+n)c_m^*c_n\mathrm{sinc}{\left(\frac{\pi}{2}(m^2-n^2)\right)} e^{-i(m-n)\phi} \left[ 1 + e^{-i(m-n)\pi} \right].
\end{eqnarray}
Since $e^{-i(m-n)\pi} = (-1)^{m-n}$, the factor in square brackets vanishes whenever $m-n$ is odd.
Hence, only terms with even $m-n$ contribute to the sum. For such terms, $m+n$ is also even since $m+n = (m-n)+2n$.
Consequently, $m^2 - n^2 = (m+n)(m-n)$ is a multiple of four and the argument of the sinc function is an integer multiple of $2 \pi$. The sinc therefore vanishes unless the argument is zero, i.e. $m=n$ or $m=-n$. However, the latter contributions vanish because of the prefactor $m+n$.
The sum reduces to
\begin{eqnarray}
\mathcal{T}_{\mathbf{QM}}(\phi, \pi/2) + \mathcal{T}_{\mathbf{QM}}(\phi + \pi, \pi/2) = 2 \sum_{m=-\infty}^\infty m | c_m|^2 = 2 \langle m \rangle.
\end{eqnarray}

To derive the difference relation, we first establish a useful property connecting the wave function at times $-T/2$ and $T/2$ for $\alpha = \pi/2$. 
From Eq.~\eqref{EQ_GEN_STATE} with time parameterized by $\alpha$, we obtain
\begin{eqnarray}
\psi(\phi,T/2) = \sum_{m = - \infty}^{\infty} c_m \frac{1}{\sqrt{2\pi}} e^{i m \phi} e^{-i m^2 \pi/2} = \sum_{m = - \infty}^{\infty} c_m \frac{1}{\sqrt{2\pi}} e^{i m (\phi + \pi)} e^{i m^2 \pi/2} = \psi(\phi + \pi ,-T/2),
\end{eqnarray}
where, in the second equality, we used
$e^{-i m^2 \pi/2} = e^{i m^2 \pi/2} e^{-i m^2 \pi} = e^{i m^2 \pi/2} e^{i m \pi}$. 
This follows from the fact $m^2$ and $m$ have the same parity for integer $m$.
This relation shows that the wave function at time $T/2$ is identical to the initial wave function, evaluated at an angle shifted by $\pi$. Let $P$ denote the probability of finding the particle initially, at time $-T/2$, in the semicircle between angles $\phi$ and $\phi + \pi$. The probability of finding it in the complementary semicircle is then $1-P$. 
Since the final probability distribution is shifted by $\pi$, the net probability transfer between the two semicircles is $1-2P$, recovering Eq.~\eqref{EQ_T_DIFFERENCE} in the main text.
Note that this result does not depend on the details of the evolution or on how many times the probability circulates around the ring.

\section{Relation between $F^{(N)}$ and $G^{(N)}$}
\label{SEC_APP_U}

Here we prove that $F^{(N)}(\phi,\alpha)=U G^{(N)}(\phi+\pi,\alpha)U^\dagger$, for all $\phi \in (0,2 \pi)$ and $\alpha \ge 0$, where $U$ is an anti-diagonal, hermitian and unitary matrix with elements $U_{mn}=e^{-im(2\phi+\pi)}\delta_{-m,n}$. 
We begin by evaluating the matrix elements of the right-hand side. 
The element in the $m$th row and $n$th column is
\begin{eqnarray}
\sum_{k,l} U_{mk} G^{(N)}_{kl} (\phi+\pi,\alpha)U_{ln}
=e^{-i(m-n)(2\phi+\pi)}G_{-m,-n}(\phi+\pi,\alpha).
\label{APP_EQ_FMN}
\end{eqnarray}
Using the definition of $G^{(N)}$ in Eq.~\eqref{EQ_G_MATRIX}, we obtain
\begin{eqnarray}
G_{-m,-n}(\phi+\pi,\alpha) & = & \frac{\alpha}{\pi}(m+n)\mathrm{sinc}{\left[\alpha(m^2-n^2)\right]}e^{i(m-n)(\phi + \pi)} + \left\lfloor m \frac{2\alpha}{\pi} \right\rfloor \Theta_{m\le-1}\delta_{mn} \nonumber \\
& = & \frac{\alpha}{\pi}(m+n)\mathrm{sinc}{\left[\alpha(m^2-n^2)\right]}e^{i(m-n)(\phi + \pi)} - \left\lceil m \frac{2\alpha}{\pi} \right\rceil \Theta_{m\ge 1}\delta_{mn},
\end{eqnarray}
where in the last line we used the identity $\lfloor m \frac{2\alpha}{\pi} \rfloor = - \lceil (-m) \frac{2\alpha}{\pi}\rceil$ and rewrote the Heaviside factor in terms of positive $m$.
Finally, substituting this expression into~\eqref{APP_EQ_FMN}, the phase $e^{-i(m-n)(2\phi+\pi)}$ leaves the second term unchanged, and combines with the phase in the first term to recover the quantum probability transport through $\phi$. 
Thus we recover the matrix element $F_{mn}^{(N)}$.


\begin{thebibliography}{28}%
\makeatletter
\providecommand \@ifxundefined [1]{%
 \@ifx{#1\undefined}
}%
\providecommand \@ifnum [1]{%
 \ifnum #1\expandafter \@firstoftwo
 \else \expandafter \@secondoftwo
 \fi
}%
\providecommand \@ifx [1]{%
 \ifx #1\expandafter \@firstoftwo
 \else \expandafter \@secondoftwo
 \fi
}%
\providecommand \natexlab [1]{#1}%
\providecommand \enquote  [1]{``#1''}%
\providecommand \bibnamefont  [1]{#1}%
\providecommand \bibfnamefont [1]{#1}%
\providecommand \citenamefont [1]{#1}%
\providecommand \href@noop [0]{\@secondoftwo}%
\providecommand \href [0]{\begingroup \@sanitize@url \@href}%
\providecommand \@href[1]{\@@startlink{#1}\@@href}%
\providecommand \@@href[1]{\endgroup#1\@@endlink}%
\providecommand \@sanitize@url [0]{\catcode `\\12\catcode `\$12\catcode
  `\&12\catcode `\#12\catcode `\^12\catcode `\_12\catcode `\%12\relax}%
\providecommand \@@startlink[1]{}%
\providecommand \@@endlink[0]{}%
\providecommand \url  [0]{\begingroup\@sanitize@url \@url }%
\providecommand \@url [1]{\endgroup\@href {#1}{\urlprefix }}%
\providecommand \urlprefix  [0]{URL }%
\providecommand \Eprint [0]{\href }%
\providecommand \doibase [0]{http://dx.doi.org/}%
\providecommand \selectlanguage [0]{\@gobble}%
\providecommand \bibinfo  [0]{\@secondoftwo}%
\providecommand \bibfield  [0]{\@secondoftwo}%
\providecommand \translation [1]{[#1]}%
\providecommand \BibitemOpen [0]{}%
\providecommand \bibitemStop [0]{}%
\providecommand \bibitemNoStop [0]{.\EOS\space}%
\providecommand \EOS [0]{\spacefactor3000\relax}%
\providecommand \BibitemShut  [1]{\csname bibitem#1\endcsname}%
\let\auto@bib@innerbib\@empty
\bibitem [{\citenamefont {Anderson}(1958)}]{Anderson1958}%
  \BibitemOpen
  \bibfield  {author} {\bibinfo {author} {\bibfnamefont {P.~W.}\ \bibnamefont
  {Anderson}},\ }\bibfield  {title} {\enquote {\bibinfo {title} {Absence of
  diffusion in certain random lattices},}\ }\href {\doibase
  10.1103/PhysRev.109.1492} {\bibfield  {journal} {\bibinfo  {journal}
  {Physical Review}\ }\textbf {\bibinfo {volume} {109}},\ \bibinfo {pages}
  {1492} (\bibinfo {year} {1958})}\BibitemShut {NoStop}%
\bibitem [{\citenamefont {Bergmann}(1983)}]{Bergmann1983}%
  \BibitemOpen
  \bibfield  {author} {\bibinfo {author} {\bibfnamefont {G.}~\bibnamefont
  {Bergmann}},\ }\bibfield  {title} {\enquote {\bibinfo {title} {Physical
  interpretation of weak localization: A time-of-flight experiment with
  conduction electrons},}\ }\href {\doibase 10.1103/PhysRevB.28.2914}
  {\bibfield  {journal} {\bibinfo  {journal} {Physical Review B}\ }\textbf
  {\bibinfo {volume} {28}},\ \bibinfo {pages} {2914} (\bibinfo {year}
  {1983})}\BibitemShut {NoStop}%
\bibitem [{\citenamefont {Grempel}, \citenamefont {Prange},\ and\ \citenamefont
  {Fishman}(1984)}]{Grempel1984}%
  \BibitemOpen
  \bibfield  {author} {\bibinfo {author} {\bibfnamefont {D.~R.}\ \bibnamefont
  {Grempel}}, \bibinfo {author} {\bibfnamefont {R.~E.}\ \bibnamefont {Prange}},
  \ and\ \bibinfo {author} {\bibfnamefont {S.}~\bibnamefont {Fishman}},\
  }\bibfield  {title} {\enquote {\bibinfo {title} {Quantum dynamics of a
  nonintegrable system},}\ }\href {\doibase 10.1103/PhysRevA.29.1639}
  {\bibfield  {journal} {\bibinfo  {journal} {Physical Review A}\ }\textbf
  {\bibinfo {volume} {29}},\ \bibinfo {pages} {1639} (\bibinfo {year}
  {1984})}\BibitemShut {NoStop}%
\bibitem [{\citenamefont {Kottos}\ and\ \citenamefont
  {Smilansky}(1997)}]{KottosSmilansky1997}%
  \BibitemOpen
  \bibfield  {author} {\bibinfo {author} {\bibfnamefont {T.}~\bibnamefont
  {Kottos}}\ and\ \bibinfo {author} {\bibfnamefont {U.}~\bibnamefont
  {Smilansky}},\ }\bibfield  {title} {\enquote {\bibinfo {title} {Quantum chaos
  on graphs},}\ }\href {\doibase 10.1103/PhysRevLett.79.4794} {\bibfield
  {journal} {\bibinfo  {journal} {Physical Review Letters}\ }\textbf {\bibinfo
  {volume} {79}},\ \bibinfo {pages} {4794} (\bibinfo {year}
  {1997})}\BibitemShut {NoStop}%
\bibitem [{\citenamefont {Schanz}\ and\ \citenamefont
  {Smilansky}(2000)}]{SchanzSmilansky2000}%
  \BibitemOpen
  \bibfield  {author} {\bibinfo {author} {\bibfnamefont {H.}~\bibnamefont
  {Schanz}}\ and\ \bibinfo {author} {\bibfnamefont {U.}~\bibnamefont
  {Smilansky}},\ }\bibfield  {title} {\enquote {\bibinfo {title}
  {Periodic-orbit theory of anderson localization on graphs},}\ }\href
  {\doibase 10.1103/PhysRevLett.84.1427} {\bibfield  {journal} {\bibinfo
  {journal} {Physical Review Letters}\ }\textbf {\bibinfo {volume} {84}},\
  \bibinfo {pages} {1427} (\bibinfo {year} {2000})}\BibitemShut {NoStop}%
\bibitem [{\citenamefont {Bracken}\ and\ \citenamefont
  {Melloy}(1994)}]{BrackenMelloy1994}%
  \BibitemOpen
  \bibfield  {author} {\bibinfo {author} {\bibfnamefont {A.~J.}\ \bibnamefont
  {Bracken}}\ and\ \bibinfo {author} {\bibfnamefont {G.~F.}\ \bibnamefont
  {Melloy}},\ }\bibfield  {title} {\enquote {\bibinfo {title} {Probability
  backflow and a new dimensionless quantum number},}\ }\href {\doibase
  10.1088/0305-4470/27/6/040} {\bibfield  {journal} {\bibinfo  {journal}
  {Journal of Physics A: Mathematical and General}\ }\textbf {\bibinfo {volume}
  {27}},\ \bibinfo {pages} {2197} (\bibinfo {year} {1994})}\BibitemShut
  {NoStop}%
\bibitem [{\citenamefont {Eveson}, \citenamefont {Fewster},\ and\ \citenamefont
  {Verch}(2005)}]{EvesonFewsterVerch2005}%
  \BibitemOpen
  \bibfield  {author} {\bibinfo {author} {\bibfnamefont {S.~P.}\ \bibnamefont
  {Eveson}}, \bibinfo {author} {\bibfnamefont {C.~J.}\ \bibnamefont {Fewster}},
  \ and\ \bibinfo {author} {\bibfnamefont {R.}~\bibnamefont {Verch}},\
  }\bibfield  {title} {\enquote {\bibinfo {title} {Quantum inequalities in
  quantum mechanics},}\ }\href {\doibase 10.1007/s00023-005-0197-9} {\bibfield
  {journal} {\bibinfo  {journal} {Annales Henri Poincare}\ }\textbf {\bibinfo
  {volume} {6}},\ \bibinfo {pages} {1} (\bibinfo {year} {2005})}\BibitemShut
  {NoStop}%
\bibitem [{\citenamefont {Berry}(2010)}]{Berry2010}%
  \BibitemOpen
  \bibfield  {author} {\bibinfo {author} {\bibfnamefont {M.~V.}\ \bibnamefont
  {Berry}},\ }\bibfield  {title} {\enquote {\bibinfo {title} {Quantum backflow,
  negative kinetic energy, and optical retro-propagation},}\ }\href {\doibase
  10.1088/1751-8113/43/41/415302} {\bibfield  {journal} {\bibinfo  {journal}
  {Journal of Physics A: Mathematical and Theoretical}\ }\textbf {\bibinfo
  {volume} {43}},\ \bibinfo {pages} {415302} (\bibinfo {year}
  {2010})}\BibitemShut {NoStop}%
\bibitem [{\citenamefont {Yearsley}\ \emph {et~al.}(2012)\citenamefont
  {Yearsley}, \citenamefont {Halliwell}, \citenamefont {Hartshorn},\ and\
  \citenamefont {Whitby}}]{Yearsley_et_al2012}%
  \BibitemOpen
  \bibfield  {author} {\bibinfo {author} {\bibfnamefont {J.~M.}\ \bibnamefont
  {Yearsley}}, \bibinfo {author} {\bibfnamefont {J.~J.}\ \bibnamefont
  {Halliwell}}, \bibinfo {author} {\bibfnamefont {R.}~\bibnamefont
  {Hartshorn}}, \ and\ \bibinfo {author} {\bibfnamefont {A.}~\bibnamefont
  {Whitby}},\ }\bibfield  {title} {\enquote {\bibinfo {title} {Analytical
  examples, measurement models, and classical limit of quantum backflow},}\
  }\href {\doibase 10.1103/PhysRevA.86.042116} {\bibfield  {journal} {\bibinfo
  {journal} {Physical Review A}\ }\textbf {\bibinfo {volume} {86}},\ \bibinfo
  {pages} {042116} (\bibinfo {year} {2012})}\BibitemShut {NoStop}%
\bibitem [{\citenamefont {Bracken}\ and\ \citenamefont
  {Melloy}(2014)}]{BrackenMelloy2014}%
  \BibitemOpen
  \bibfield  {author} {\bibinfo {author} {\bibfnamefont {A.~J.}\ \bibnamefont
  {Bracken}}\ and\ \bibinfo {author} {\bibfnamefont {G.~F.}\ \bibnamefont
  {Melloy}},\ }\bibfield  {title} {\enquote {\bibinfo {title} {Waiting for the
  quantum bus: The flow of negative probability},}\ }\href {\doibase
  10.1016/j.shpsb.2014.09.001} {\bibfield  {journal} {\bibinfo  {journal}
  {Studies in History and Philosophy of Science Part B: Studies in History and
  Philosophy of Modern Physics}\ }\textbf {\bibinfo {volume} {48}},\ \bibinfo
  {pages} {13} (\bibinfo {year} {2014})}\BibitemShut {NoStop}%
\bibitem [{\citenamefont {Penz}\ \emph {et~al.}(2006)\citenamefont {Penz},
  \citenamefont {Gr\"ubl}, \citenamefont {Kreidl},\ and\ \citenamefont
  {Wagner}}]{Penz2006}%
  \BibitemOpen
  \bibfield  {author} {\bibinfo {author} {\bibfnamefont {M.}~\bibnamefont
  {Penz}}, \bibinfo {author} {\bibfnamefont {G.}~\bibnamefont {Gr\"ubl}},
  \bibinfo {author} {\bibfnamefont {S.}~\bibnamefont {Kreidl}}, \ and\ \bibinfo
  {author} {\bibfnamefont {P.}~\bibnamefont {Wagner}},\ }\bibfield  {title}
  {\enquote {\bibinfo {title} {A new approach to quantum backflow},}\ }\href
  {\doibase 10.1088/0305-4470/39/3/001} {\bibfield  {journal} {\bibinfo
  {journal} {Journal of Physics A: Mathematical and General}\ }\textbf
  {\bibinfo {volume} {39}},\ \bibinfo {pages} {423--433} (\bibinfo {year}
  {2006})}\BibitemShut {NoStop}%
\bibitem [{\citenamefont {Fewster}\ and\ \citenamefont
  {Kirk-Karakaya}(2025)}]{Fewster2025}%
  \BibitemOpen
  \bibfield  {author} {\bibinfo {author} {\bibfnamefont {C.~J.}\ \bibnamefont
  {Fewster}}\ and\ \bibinfo {author} {\bibfnamefont {H.~J.}\ \bibnamefont
  {Kirk-Karakaya}},\ }\bibfield  {title} {\enquote {\bibinfo {title} {Repeated
  quantum backflow and overflow},}\ }\href {\doibase 10.1098/rspa.2025.0577}
  {\bibfield  {journal} {\bibinfo  {journal} {Proceedings of the Royal Society
  A: Mathematical, Physical and Engineering Sciences}\ }\textbf {\bibinfo
  {volume} {481}},\ \bibinfo {pages} {20250577} (\bibinfo {year}
  {2025})}\BibitemShut {NoStop}%
\bibitem [{\citenamefont {Halliwell}\ \emph {et~al.}(2013)\citenamefont
  {Halliwell}, \citenamefont {Gillman}, \citenamefont {Lennon}, \citenamefont
  {Patel},\ and\ \citenamefont {Ramirez}}]{Halliwell2013}%
  \BibitemOpen
  \bibfield  {author} {\bibinfo {author} {\bibfnamefont {J.~J.}\ \bibnamefont
  {Halliwell}}, \bibinfo {author} {\bibfnamefont {E.}~\bibnamefont {Gillman}},
  \bibinfo {author} {\bibfnamefont {O.}~\bibnamefont {Lennon}}, \bibinfo
  {author} {\bibfnamefont {M.}~\bibnamefont {Patel}}, \ and\ \bibinfo {author}
  {\bibfnamefont {I.}~\bibnamefont {Ramirez}},\ }\bibfield  {title} {\enquote
  {\bibinfo {title} {Quantum backflow states from eigenstates of the
  regularized current operator},}\ }\href@noop {} {\bibfield  {journal}
  {\bibinfo  {journal} {Journal of Physics A: Mathematical and Theoretical}\
  }\textbf {\bibinfo {volume} {46}},\ \bibinfo {pages} {475303} (\bibinfo
  {year} {2013})}\BibitemShut {NoStop}%
\bibitem [{\citenamefont {Eliezer}, \citenamefont {Zacharias},\ and\
  \citenamefont {Bahabad}(2020)}]{Eliezer2020}%
  \BibitemOpen
  \bibfield  {author} {\bibinfo {author} {\bibfnamefont {Y.}~\bibnamefont
  {Eliezer}}, \bibinfo {author} {\bibfnamefont {T.}~\bibnamefont {Zacharias}},
  \ and\ \bibinfo {author} {\bibfnamefont {A.}~\bibnamefont {Bahabad}},\
  }\bibfield  {title} {\enquote {\bibinfo {title} {Observation of optical
  backflow},}\ }\href {\doibase 10.1364/OPTICA.371494} {\bibfield  {journal}
  {\bibinfo  {journal} {Optica}\ }\textbf {\bibinfo {volume} {7}},\ \bibinfo
  {pages} {72--76} (\bibinfo {year} {2020})}\BibitemShut {NoStop}%
\bibitem [{\citenamefont {Palmero}\ \emph {et~al.}(2013)\citenamefont
  {Palmero}, \citenamefont {Torrontegui}, \citenamefont {Muga},\ and\
  \citenamefont {Modugno}}]{Palmero2013}%
  \BibitemOpen
  \bibfield  {author} {\bibinfo {author} {\bibfnamefont {M.}~\bibnamefont
  {Palmero}}, \bibinfo {author} {\bibfnamefont {E.}~\bibnamefont
  {Torrontegui}}, \bibinfo {author} {\bibfnamefont {J.~G.}\ \bibnamefont
  {Muga}}, \ and\ \bibinfo {author} {\bibfnamefont {M.}~\bibnamefont
  {Modugno}},\ }\bibfield  {title} {\enquote {\bibinfo {title} {Detecting
  quantum backflow by the density of a bose-einstein condensate},}\ }\href
  {\doibase 10.1103/PhysRevA.87.053618} {\bibfield  {journal} {\bibinfo
  {journal} {Physical Review A}\ }\textbf {\bibinfo {volume} {87}},\ \bibinfo
  {pages} {053618} (\bibinfo {year} {2013})}\BibitemShut {NoStop}%
\bibitem [{\citenamefont {Miller}\ \emph {et~al.}(2021)\citenamefont {Miller},
  \citenamefont {Yuan}, \citenamefont {Dumke},\ and\ \citenamefont
  {Paterek}}]{Miller2021}%
  \BibitemOpen
  \bibfield  {author} {\bibinfo {author} {\bibfnamefont {M.}~\bibnamefont
  {Miller}}, \bibinfo {author} {\bibfnamefont {W.~C.}\ \bibnamefont {Yuan}},
  \bibinfo {author} {\bibfnamefont {R.}~\bibnamefont {Dumke}}, \ and\ \bibinfo
  {author} {\bibfnamefont {T.}~\bibnamefont {Paterek}},\ }\bibfield  {title}
  {\enquote {\bibinfo {title} {Experiment-friendly formulation of quantum
  backflow},}\ }\href {\doibase 10.22331/q-2021-01-11-379} {\bibfield
  {journal} {\bibinfo  {journal} {Quantum}\ }\textbf {\bibinfo {volume} {5}},\
  \bibinfo {pages} {379} (\bibinfo {year} {2021})}\BibitemShut {NoStop}%
\bibitem [{\citenamefont {Barbier}\ and\ \citenamefont
  {Goussev}(2021)}]{BarbierGoussev2021}%
  \BibitemOpen
  \bibfield  {author} {\bibinfo {author} {\bibfnamefont {M.}~\bibnamefont
  {Barbier}}\ and\ \bibinfo {author} {\bibfnamefont {A.}~\bibnamefont
  {Goussev}},\ }\bibfield  {title} {\enquote {\bibinfo {title} {On the
  experiment-friendly formulation of quantum backflow},}\ }\href {\doibase
  10.22331/q-2021-09-07-536} {\bibfield  {journal} {\bibinfo  {journal}
  {Quantum}\ }\textbf {\bibinfo {volume} {5}},\ \bibinfo {pages} {536}
  (\bibinfo {year} {2021})}\BibitemShut {NoStop}%
\bibitem [{\citenamefont {Daniel}\ \emph {et~al.}(2022)\citenamefont {Daniel},
  \citenamefont {Ghosh}, \citenamefont {Gorzkowski},\ and\ \citenamefont
  {Lapkiewicz}}]{Daniel2022}%
  \BibitemOpen
  \bibfield  {author} {\bibinfo {author} {\bibfnamefont {A.}~\bibnamefont
  {Daniel}}, \bibinfo {author} {\bibfnamefont {B.}~\bibnamefont {Ghosh}},
  \bibinfo {author} {\bibfnamefont {B.}~\bibnamefont {Gorzkowski}}, \ and\
  \bibinfo {author} {\bibfnamefont {R.}~\bibnamefont {Lapkiewicz}},\ }\bibfield
   {title} {\enquote {\bibinfo {title} {Demonstrating backflow in classical two
  beams' interference},}\ }\href {\doibase 10.1088/1367-2630/aca70b} {\bibfield
   {journal} {\bibinfo  {journal} {New Journal of Physics}\ }\textbf {\bibinfo
  {volume} {24}},\ \bibinfo {pages} {123011} (\bibinfo {year}
  {2022})}\BibitemShut {NoStop}%
\bibitem [{\citenamefont {Goussev}(2021)}]{Goussev2021}%
  \BibitemOpen
  \bibfield  {author} {\bibinfo {author} {\bibfnamefont {A.}~\bibnamefont
  {Goussev}},\ }\bibfield  {title} {\enquote {\bibinfo {title} {Quantum
  backflow in a ring},}\ }\href {\doibase 10.1103/PhysRevA.103.022217}
  {\bibfield  {journal} {\bibinfo  {journal} {Physical Review A}\ }\textbf
  {\bibinfo {volume} {103}},\ \bibinfo {pages} {022217} (\bibinfo {year}
  {2021})}\BibitemShut {NoStop}%
\bibitem [{\citenamefont {Goussev}\ \emph {et~al.}(2024)\citenamefont
  {Goussev}, \citenamefont {Quinque}, \citenamefont {Joo},\ and\ \citenamefont
  {Burbanks}}]{GoussevEtAl2024}%
  \BibitemOpen
  \bibfield  {author} {\bibinfo {author} {\bibfnamefont {A.}~\bibnamefont
  {Goussev}}, \bibinfo {author} {\bibfnamefont {F.}~\bibnamefont {Quinque}},
  \bibinfo {author} {\bibfnamefont {J.}~\bibnamefont {Joo}}, \ and\ \bibinfo
  {author} {\bibfnamefont {A.}~\bibnamefont {Burbanks}},\ }\bibfield  {title}
  {\enquote {\bibinfo {title} {Quantum backflow current in a ring: Optimal
  bounds and fractality},}\ }\href {\doibase 10.1103/PhysRevA.110.022216}
  {\bibfield  {journal} {\bibinfo  {journal} {Physical Review A}\ }\textbf
  {\bibinfo {volume} {110}},\ \bibinfo {pages} {022216} (\bibinfo {year}
  {2024})}\BibitemShut {NoStop}%
\bibitem [{\citenamefont {Ghosh}\ \emph {et~al.}(2023)\citenamefont {Ghosh},
  \citenamefont {Daniel}, \citenamefont {Gorzkowski},\ and\ \citenamefont
  {Lapkiewicz}}]{Ghosh2023}%
  \BibitemOpen
  \bibfield  {author} {\bibinfo {author} {\bibfnamefont {B.}~\bibnamefont
  {Ghosh}}, \bibinfo {author} {\bibfnamefont {A.}~\bibnamefont {Daniel}},
  \bibinfo {author} {\bibfnamefont {B.}~\bibnamefont {Gorzkowski}}, \ and\
  \bibinfo {author} {\bibfnamefont {R.}~\bibnamefont {Lapkiewicz}},\ }\bibfield
   {title} {\enquote {\bibinfo {title} {Azimuthal backflow in light carrying
  orbital angular momentum},}\ }\href {\doibase 10.1364/OPTICA.495710}
  {\bibfield  {journal} {\bibinfo  {journal} {Optica}\ }\textbf {\bibinfo
  {volume} {10}},\ \bibinfo {pages} {1217--1222} (\bibinfo {year}
  {2023})}\BibitemShut {NoStop}%
\bibitem [{\citenamefont {Zhang}\ \emph {et~al.}(2025)\citenamefont {Zhang},
  \citenamefont {Huang}, \citenamefont {Dong}, \citenamefont {Rong},
  \citenamefont {Xu}, \citenamefont {Gu},\ and\ \citenamefont
  {Xiao}}]{Zhang2025}%
  \BibitemOpen
  \bibfield  {author} {\bibinfo {author} {\bibfnamefont {Z.~F.}\ \bibnamefont
  {Zhang}}, \bibinfo {author} {\bibfnamefont {P.~F.}\ \bibnamefont {Huang}},
  \bibinfo {author} {\bibfnamefont {S.~C.}\ \bibnamefont {Dong}}, \bibinfo
  {author} {\bibfnamefont {Y.~X.}\ \bibnamefont {Rong}}, \bibinfo {author}
  {\bibfnamefont {J.~S.}\ \bibnamefont {Xu}}, \bibinfo {author} {\bibfnamefont
  {Y.~J.}\ \bibnamefont {Gu}}, \ and\ \bibinfo {author} {\bibfnamefont
  {Y.}~\bibnamefont {Xiao}},\ }\bibfield  {title} {\enquote {\bibinfo {title}
  {Observation of single-photon azimuthal backflow with weak measurement},}\
  }\href@noop {} {\bibfield  {journal} {\bibinfo  {journal} {Optics Letters}\
  }\textbf {\bibinfo {volume} {50}},\ \bibinfo {pages} {333--336} (\bibinfo
  {year} {2025})}\BibitemShut {NoStop}%
\bibitem [{\citenamefont {Goussev}(2019)}]{Goussev2019}%
  \BibitemOpen
  \bibfield  {author} {\bibinfo {author} {\bibfnamefont {A.}~\bibnamefont
  {Goussev}},\ }\bibfield  {title} {\enquote {\bibinfo {title} {Equivalence
  between quantum backflow and classically forbidden probability flow in a
  diffraction-in-time problem},}\ }\href {\doibase 10.1103/PhysRevA.99.043626}
  {\bibfield  {journal} {\bibinfo  {journal} {Physical Review A}\ }\textbf
  {\bibinfo {volume} {99}},\ \bibinfo {pages} {043626} (\bibinfo {year}
  {2019})}\BibitemShut {NoStop}%
\bibitem [{\citenamefont {Paterek}\ and\ \citenamefont
  {Goussev}(2026)}]{PaterekGoussev2026}%
  \BibitemOpen
  \bibfield  {author} {\bibinfo {author} {\bibfnamefont {T.}~\bibnamefont
  {Paterek}}\ and\ \bibinfo {author} {\bibfnamefont {A.}~\bibnamefont
  {Goussev}},\ }\bibfield  {title} {\enquote {\bibinfo {title} {General quantum
  backflow in realistic wave packets},}\ }\href {\doibase 10.1103/tm9s-pkg5}
  {\bibfield  {journal} {\bibinfo  {journal} {Physical Review Letters}\
  }\textbf {\bibinfo {volume} {136}},\ \bibinfo {pages} {090202} (\bibinfo
  {year} {2026})}\BibitemShut {NoStop}%
\bibitem [{\citenamefont {Zaw}\ \emph {et~al.}(2022)\citenamefont {Zaw},
  \citenamefont {Aw}, \citenamefont {Lasmar},\ and\ \citenamefont
  {Scarani}}]{Zaw2022}%
  \BibitemOpen
  \bibfield  {author} {\bibinfo {author} {\bibfnamefont {L.~H.}\ \bibnamefont
  {Zaw}}, \bibinfo {author} {\bibfnamefont {C.~C.}\ \bibnamefont {Aw}},
  \bibinfo {author} {\bibfnamefont {Z.}~\bibnamefont {Lasmar}}, \ and\ \bibinfo
  {author} {\bibfnamefont {V.}~\bibnamefont {Scarani}},\ }\bibfield  {title}
  {\enquote {\bibinfo {title} {Detecting quantumness in uniform precessions},}\
  }\href {\doibase 10.1103/PhysRevA.106.032222} {\bibfield  {journal} {\bibinfo
   {journal} {Physical Review A}\ }\textbf {\bibinfo {volume} {106}},\ \bibinfo
  {pages} {032222} (\bibinfo {year} {2022})}\BibitemShut {NoStop}%
\bibitem [{\citenamefont {Zaw}\ and\ \citenamefont
  {Scarani}(2025)}]{ZawScarani2025}%
  \BibitemOpen
  \bibfield  {author} {\bibinfo {author} {\bibfnamefont {L.~H.}\ \bibnamefont
  {Zaw}}\ and\ \bibinfo {author} {\bibfnamefont {V.}~\bibnamefont {Scarani}},\
  }\bibfield  {title} {\enquote {\bibinfo {title} {All three-angle variants of
  tsirelson's precession protocol, and improved bounds for wedge integrals of
  wigner functions},}\ }\href {\doibase 10.1038/s41534-025-01098-7} {\bibfield
  {journal} {\bibinfo  {journal} {npj Quantum Information}\ }\textbf {\bibinfo
  {volume} {11}},\ \bibinfo {pages} {152} (\bibinfo {year} {2025})}\BibitemShut
  {NoStop}%
\bibitem [{\citenamefont {Trillo}, \citenamefont {Le},\ and\ \citenamefont
  {Navascu{\'e}s}(2023)}]{Trillo2023}%
  \BibitemOpen
  \bibfield  {author} {\bibinfo {author} {\bibfnamefont {D.}~\bibnamefont
  {Trillo}}, \bibinfo {author} {\bibfnamefont {T.~P.}\ \bibnamefont {Le}}, \
  and\ \bibinfo {author} {\bibfnamefont {M.}~\bibnamefont {Navascu{\'e}s}},\
  }\bibfield  {title} {\enquote {\bibinfo {title} {Quantum advantages for
  transportation tasks---projectiles, rockets and quantum backflow},}\ }\href
  {\doibase 10.1038/s41534-023-00739-z} {\bibfield  {journal} {\bibinfo
  {journal} {npj Quantum Information}\ }\textbf {\bibinfo {volume} {9}},\
  \bibinfo {pages} {69} (\bibinfo {year} {2023})}\BibitemShut {NoStop}%
\bibitem [{\citenamefont {Meyer}(2000)}]{meyer2000matrix}%
  \BibitemOpen
  \bibfield  {author} {\bibinfo {author} {\bibfnamefont {C.~D.}\ \bibnamefont
  {Meyer}},\ }\href@noop {} {\emph {\bibinfo {title} {Matrix Analysis and
  Applied Linear Algebra}}}\ (\bibinfo  {publisher} {Society for Industrial and
  Applied Mathematics},\ \bibinfo {address} {Philadelphia, PA},\ \bibinfo
  {year} {2000})\BibitemShut {NoStop}%
\end{thebibliography}
\end{document}